\documentclass[conference]{IEEEtran}
\IEEEoverridecommandlockouts
\usepackage{cite}
\usepackage{amsmath,amssymb,amsfonts}
\usepackage{algorithmic}
\usepackage{graphicx}
\usepackage{textcomp}
\usepackage{xcolor}
\usepackage{booktabs}
\usepackage{url}
\usepackage{tabularx}
\usepackage{subfig}
\usepackage{CJKutf8}

\graphicspath{{figures/}}
\def\BibTeX{{\rm B\kern-.05em{\sc i\kern-.025em b}\kern-.08em
    T\kern-.1667em\lower.7ex\hbox{E}\kern-.125emX}}

\begin{document}

\title{Praise Attracts, Blame Echoes: Suspected Foreign Influence in Korean News Discussions on YouTube}
\definecolor{hongblue}{RGB}{0,100,200}

\newcommand{\hong}[1]{\textcolor{hongblue}{#1}}

\author{
\begin{tabular}{@{}c@{}}
{\normalfont
Hyeonseung Kim\textsuperscript{1,2} \quad
Jaehong Kim\textsuperscript{1} \quad
Meeyoung Cha\textsuperscript{2,1,\textdagger} \quad
Wonjae Lee\textsuperscript{1,\textdagger}} \\
\small
\textsuperscript{1}Korea Advanced Institute of Science \& Technology (KAIST), Daejeon, South Korea \\
\small
\textsuperscript{2}Max Planck Institute for Security and Privacy (MPI-SP), Bochum, Germany \\
\small
\textit{\{kimyeonz,~luke.4.18,~meeyoungcha,~wnjlee\}@kaist.ac.kr}
\end{tabular}
}

\maketitle

\thispagestyle{plain}
\pagestyle{plain}

\renewcommand{\thefootnote}{\fnsymbol{footnote}}
\footnotetext[2]{Corresponding authors.}
\renewcommand{\thefootnote}{\arabic{footnote}}
\setcounter{footnote}{0}

\begin{abstract}
Online news comment sections are highly vulnerable to coordinated and deceptive participation. This paper analyzes 67 million comments posted by 2.9 million users on 296,497 videos from seven major Korean news channels during a period of high political volatility (including martial law), examining the patterns of foreign state-suspected influence campaigns on YouTube. We identify 6,291 suspected accounts that form a tightly knit network consistent with coordination, replying to one another and repeatedly interacting within the same threads and with the same accounts. Compared with ordinary accounts, these accounts focus more on foreign geopolitical actors and less on Korean domestic politics, characteristically pairing in-group praise of a specific state with condemnation of Korea. The praise acts as an engagement magnet, attracting more replies from ordinary users, whereas the condemnation is amplified mainly within the suspected network. Our findings reveal that the impact of suspected foreign influence operations extends far beyond individual posts, actively reshaping the surrounding civic discourse and demonstrating how state-aligned narratives can organically diffuse across threaded online spaces.

\end{abstract}


\section{Introduction}
\label{sec:introduction}

\noindent
As wide access to social platforms transforms news consumption into an inherently international discourse, online news comment sections have become an important space for public discussion that is also vulnerable to coordinated, deceptive manipulation. Such adversarial activity has been documented across global platforms including Twitter, Reddit, and Telegram, where state-sponsored actors and operation-linked accounts exploit everyday social spaces to disseminate propaganda across a wide array of topics~\cite{im2020still, saeed2022trollmagnifier, kireev2025characterizing}.
These localized campaigns can have deep systemic roots; for instance, longitudinal research has detected sustained commenting activity by foreign state-suspected accounts actively targeting domestic affairs over a span of nearly twenty years~\cite{kim2026troll}.


\begin{figure*}[!t]
\centering
\includegraphics[width=\textwidth]{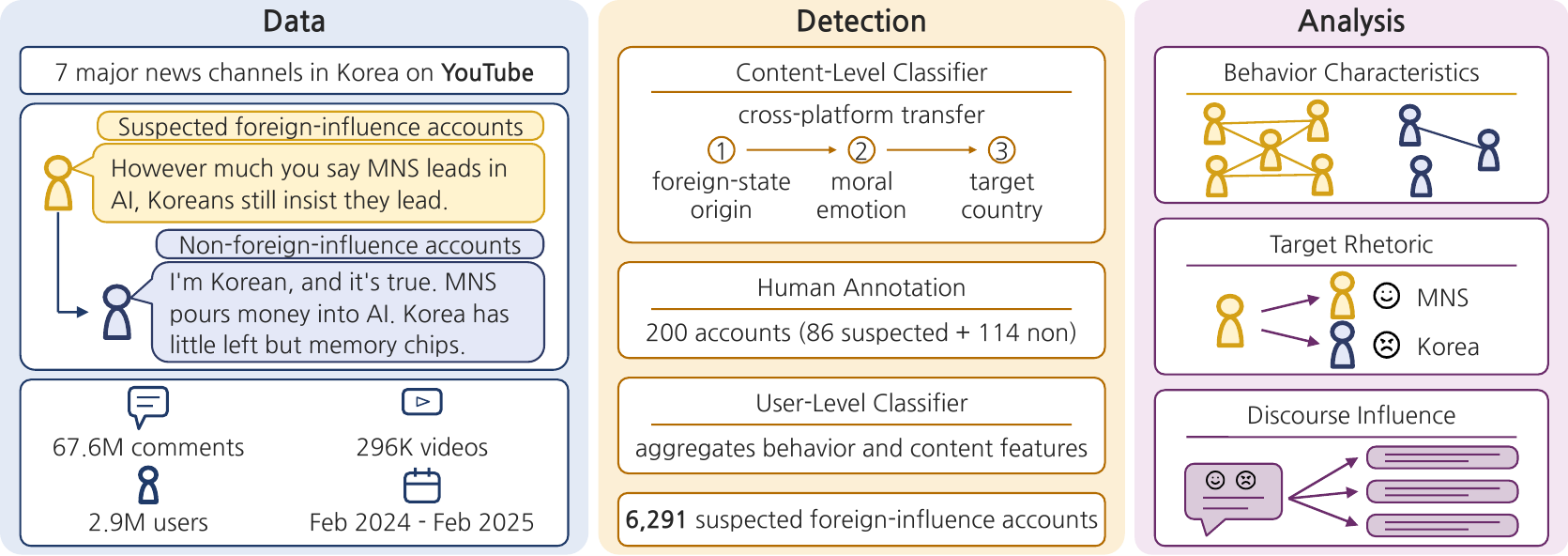}
\caption{Framework for data collection, suspected foreign-influence account detection, and comparative analysis. (i) Data collection gathers 67.6M comments posted by 2.9M users on 296,497 videos from seven major Korean YouTube news channels (Section~\ref{sec:data}). (ii) The detection pipeline transfers a content-level classifier from Naver News, incorporates human annotation of 200 candidate users, and applies user-level classification to identify 6,291 suspected foreign-influence accounts (Section~\ref{sec:method}). (iii) The identified accounts are compared against non-foreign-influence users across multiple dimensions (Section~\ref{sec:analysis}).}
\label{fig:framework}
\end{figure*}

This paper examines suspected foreign influence operations within South Korean news discussions on YouTube during a period of intense political volatility. Using a large-scale dataset of 67,633,641 comments posted by 2,891,471 users on 296,497 videos from seven major Korean news channels spanning February 2024 to February 2025 (i.e., a period that included a National Assembly election, a martial law declaration, and a presidential impeachment motion), we address three guiding questions: (1) can accounts exhibiting foreign-influence signals be systematically identified? (2) which geopolitical topics and rhetorics do they prioritize? and (3) how do ordinary accounts and other suspected foreign-influence accounts respond to these rhetorics?


To answer these questions, we transfer a content-level classifier trained on two decades of comments from Naver News, South Korea's dominant online news platform~\cite{kim2026troll}, aggregate its signals at the user level, and verify candidate accounts through independent human annotation. The resulting pipeline identifies 6,291 suspected foreign-influence accounts. We then utilize the platform's threaded comment sections to observe the network pattern based on who responds to whom.
Fig.~\ref{fig:framework} provides an overview of the framework, spanning data collection, the detection of suspected foreign-influence accounts, and an analysis of these accounts across multiple dimensions relative to general accounts.

We make three key findings. First, these accounts exhibit behavioral patterns consistent with strategic coordination; they reply within one another’s comment threads at significantly higher rates than a control group matched on activity and topical interest, and repeatedly reply within the same threads and to the same accounts. 
Second, compared with ordinary accounts, they lean more toward international relations and less toward Korean domestic politics; these accounts systematically pair in-group praise of geopolitical actors with the condemnation of South Korea. 
Third, the two rhetorics lead to different responses; in-group praise serves as a major engagement magnet, drawing nearly three times as many replies from ordinary accounts at its maximum intensity as at its minimum, whereas the condemnation content remains heavily concentrated within the suspected network itself.


These findings suggest that suspected foreign-influence activity in YouTube comment spaces is not defined by activity volume alone. The clearest distinction appears in the combination of geopolitical content orientation, Korea-directed condemnation, and dense reply structures among suspected accounts. We return to these patterns in the discussion, where we consider how such activity can be examined not only through individual accounts and comments, but also through the reply relationships and comment threads that form around them. These observations can inform how platforms and observatories monitor suspicious activity, prioritize review, and measure influence in threaded comment spaces.

We make the following contributions:

\begin{itemize}
  \item \textbf{Large-scale empirical analysis.} We provide a comprehensive analysis of suspected foreign-influence activity in Korean news discussions on YouTube, a setting where such activity had not been previously characterized, covering 67M comments over a politically volatile year.
  
  \item \textbf{Identification and coordination patterns.} We isolate 6,291 suspected foreign-influence accounts through a detection pipeline built on human-verified labels and show they exhibit relational patterns consistent with coordination, such as dense inter-replying and shared reply threads and targets.
  
  \item \textbf{Discourse response analysis.} We examine how the rhetoric of suspected foreign-influence accounts draws replies from ordinary accounts and other suspected accounts, revealing that state-aligned praise attracts more replies and actively diffuses hostile, country-directed condemnation among the general user base, whereas condemnation stays mainly within the suspected network.
\end{itemize}


\section{Related Work}
\label{sec:related_work}

\subsection{Influence Operation Detection}

\noindent
Detection methods in this area broadly operate at two levels: content-level classification and account-level classification. Content-level approaches identify operation-related posts using content and link-level signals, such as linguistic patterns and URL-sharing behavior~\cite{alizadeh2020content,kireev2025characterizing}. Account-level approaches instead model users based on behavioral and relational signals, such as daily posting volume, temporal activity patterns, network or co-engagement patterns, and interactions with previously identified operation-linked accounts~\cite{im2020still,saeed2022trollmagnifier}. Our approach combines these two lines of work. We first classify comments based on content-level signals and then aggregate these predictions with account-level behavioral features to identify suspected operation-linked accounts.

\subsection{Strategy Analysis}
Prior research shows that accounts involved in foreign influence operations often use moral-emotional rhetoric more heavily than ordinary users in ways that can deepen polarization~\cite{simchon2022troll}. Moral-emotional content is especially effective online: it tends to attract higher engagement, such as retweets, likes, and comments, which amplifies its diffusion~\cite{brady2017emotion,kim2024moral,park2026moral}. Existing work has largely focused on this reach, that is, how widely and how often such messages travel. Far less is known about the discourse that forms once ordinary users respond, namely, what they say and how they take up the original framing. We address this gap by analyzing reply threads to examine how the rhetorical strategies of suspected operation-linked accounts are taken up, extended, or redirected by other users.

\subsection{Coordinated Inauthentic Behavior}
Prior work has shown that coordinated accounts can leave detectable traces in collective behavioral patterns, even when each individual account appears innocuous in isolation~\cite{pacheco2021,nizzoli2021}. Network-based approaches extract behavioral traces such as co-retweets, shared content engagement, and synchronized activity to construct coordination networks, identifying clusters of accounts acting in concert across political events including U.S. elections and the Hong Kong protests~\cite{pacheco2021}. Many coordinated campaigns involve accounts operated by humans rather than bots, and coordination has been shown to be largely independent of automation, making bot detection alone insufficient to uncover such activity~\cite{pacheco2021,nizzoli2021}. We extend this line of work to Korean news comment threads on YouTube and show that dense bidirectional reply networks and repeated interaction within the same threads and targets can reveal coordination among suspected accounts.

\section{Data}
\label{sec:data}

\subsection{YouTube Platform}
\label{sec:platform}

\noindent YouTube is a global video-sharing platform with billions of monthly logged-in users, hosting public discourse across more than 100 countries and 80 languages~\cite{youtube_press}. Each video hosts a threaded comment section in which any registered user may post, reply, and interact. Channel identifiers are public, and engagement metadata including reply counts and like counts are accessible via the official data API. These features create an environment that can support coordinated influence activity. Users can engage repeatedly within the same videos and across multiple channel communities, with politically consequential dynamics documented on the platform~\cite{ribeiro2020youtube}.

\subsection{Data Collection}
\label{sec:collection}

\noindent\textbf{Sources and scope.}
We collected data from seven major Korean news channels using a combination of the official YouTube Data API v3\footnote{\url{https://developers.google.com/youtube/v3}} and the open-source collection tool yt-dlp\footnote{\url{https://github.com/yt-dlp/yt-dlp}}.
The selected channels represent the primary broadcast and cable networks that publish Korean political and social news on YouTube, comprising MBC, JTBC, SBS, YTN, Channel A, KBS, and TV Chosun.
These channels collectively account for the dominant share of Korean news commentary on the platform, providing broad coverage of both legacy broadcast and newer cable formats with distinct editorial orientations.

\begin{table}[t]
\centering
\caption{Dataset statistics by major news channel. Total reports the unique user counts across all channels.}
\label{tab:dataset}
\begin{tabular}{lrrr}
\toprule
Channel & Videos & Comments & Users \\
\midrule
MBC         & 49,495  & 23,053,317 & 1,657,286 \\
JTBC        & 35,470  & 14,959,691 & 1,541,219 \\
SBS         & 40,211  &  9,368,571 & 1,243,923 \\
YTN         & 78,883  &  7,383,475 & 1,031,488 \\
Channel A   & 19,511  &  5,101,655 &   846,711 \\
KBS         & 50,401  &  4,342,405 &   854,177 \\
TV Chosun   & 22,526  &  3,424,527 &   577,676 \\
\midrule
Total       & 296,497 & 67,633,641 & 2,891,471 \\
\bottomrule
\end{tabular}
\end{table}

\smallskip
\noindent\textbf{Collection period and content.}
Building on prior work on foreign influence in Korean news commentary~\cite{kim2026troll}, we targeted major political events where suspected foreign-influence accounts are particularly active, collecting data from February 2024 to February 2025 to cover the National Assembly election, martial law declaration, and impeachment motion.
For each channel, we collected publicly accessible videos and their associated comments, excluding deleted and restricted videos, together with video-level metadata (channel name, upload date, and duration) and engagement metrics (view count, like count, and comment count).
Videos for which no comments were present at the time of collection are excluded from the corpus.
The resulting corpus contains 67,633,641 comments posted by 2,891,471 unique users across 296,497 videos (Table~\ref{tab:dataset}).
Comment volume is highly concentrated, with MBC, JTBC, and SBS together accounting for 70.1\% of all comments despite contributing only 42.2\% of the video inventory. The 2,891,471 unique users in total are fewer than the sum of the per-channel user counts (7.8 million), because many users post comments across multiple channels.

\section{Method}
\label{sec:method}

\begin{figure*}[!t]
\centering
\includegraphics[width=\textwidth]{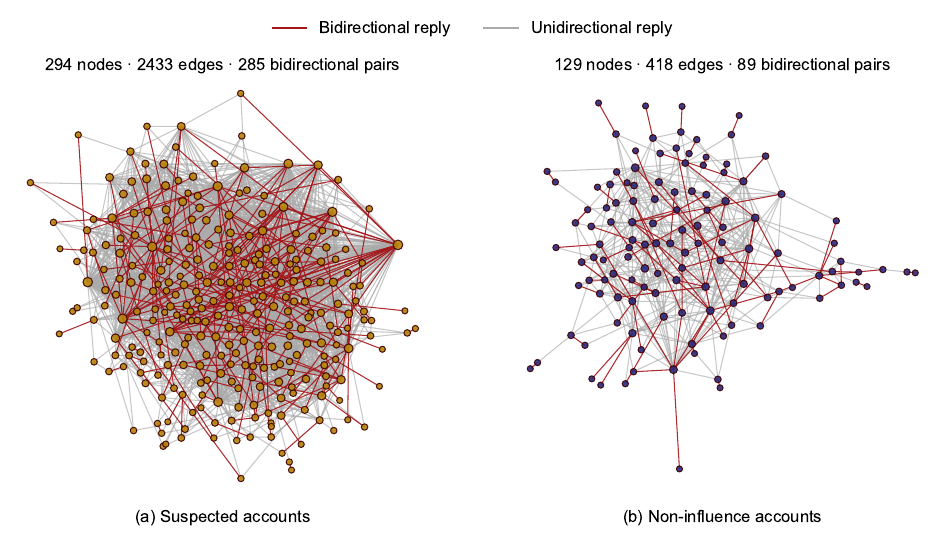}
\caption{Reply network comparison for accounts participating in at least one bidirectional reply pair. Suspected foreign-influence accounts form more bidirectional reply pairs (285 vs.\ 89) and a denser reply network than a matched control group of 6,291 non-foreign-influence accounts. Gray edges denote unidirectional replies, and dark red edges denote bidirectional reply pairs. Detailed network statistics for all accounts in each group are reported in Section~\ref{sec:network}.}
\label{fig:network}
\end{figure*}

\noindent We apply the detection framework to 67,633,641 comments from Korean news channels on YouTube, contributed by 2,891,471 unique users.
The framework proceeds in three stages.
First, a pre-trained content-level classifier assigns hierarchical foreign-influence probability scores to each comment, and these scores are aggregated per user (Section~\ref{sec:content_level}).
Second, 100 candidate users from the high foreign-influence probability pool and 100 from the low foreign-influence probability pool are sampled and independently annotated by three annotators to produce verified labels (Section~\ref{sec:annotation}).
Third, the verified labels are used to train a supervised user-level classifier, which is applied to the remaining 2,891,271 users to identify suspected foreign-influence accounts for behavioral and discourse analysis.

\subsection{Content-Level Foreign-Influence Detection}
\label{sec:content_level}

\noindent We apply the KcELECTRA classifier~\cite{kim2026troll} to each YouTube comment.
The model was trained on comments from Naver News, South Korea's dominant online news platform, and applied to 112 million comments spanning two decades.
It consists of 18 classifiers organized into three types.
Two binary classifiers produce independent predictions. One assigns a foreign-influence label to each comment, and the other identifies whether the author exhibits signs of foreign state-suspected origin.
Three multi-label classifiers handle cases where a single comment can simultaneously express multiple signals. One predicts the type of moral emotion present, and the others predict the geopolitical entities associated with it.
Thirteen token-level classifiers use BIO tagging to identify the specific text spans within a comment that triggered each prediction, providing human-interpretable rationales for every classification decision.
The classifier contains approximately 0.1 billion parameters.

The hierarchy captures three dimensions of suspected foreign-influence commenting behavior.

\begin{itemize}
    \item \textbf{Level 1: Foreign state-suspected origin.} Whether the commenter's writing style suggests foreign state-suspected authorship (e.g., the use of a non-Korean language, expressions uncommon among Korean speakers, or culturally specific expressions).

    \item \textbf{Level 2: Moral emotion.} Whether the comment expresses a moral emotion toward a sociopolitical target.
    Following the moral emotions framework~\cite{haidt2003moral,brady2020mad}, we distinguish two categories of other-directed moral emotion. \textit{Other condemning} emotions criticize or delegitimize a perceived out-group, and \textit{Other praising} emotions affirm or elevate a perceived in-group.
    The combined use of both emotion types signals in-group and out-group boundaries, a dynamic associated with disproportionate spread in politically engaged online communities~\cite{brady2017emotion} and a key signal for coordinated influence content.

    \item \textbf{Level 3: Target country.} Which geopolitical entity is the target of that emotion. The five categories are \textsf{Korea} (the target country), \textsf{MNS} (major neighboring state, the suspected country of foreign-state origin)\footnote{MNS denotes a major neighboring state of South Korea. The country label is anonymized to focus on behavioral and discourse patterns rather than geopolitical conflict.}, \textsf{Rivals} (countries in strategic opposition to MNS, such as the United States or Japan), \textsf{Partners} (countries aligned with MNS, such as Russia), and \textsf{Unknown}.
\end{itemize}

A comment receives a foreign-influence label only when all three levels are simultaneously positive, meaning suspected foreign origin, a moral emotion, and a target consistent with foreign-influence patterns. The original model uses IP-based writing region metadata for Level 1.
YouTube does not expose this information, so we apply Lingua~\cite{lingua}, a multilingual language detection model, to each comment and use the resulting language confidence scores to classify the countries from which each account is suspected to originate, which replaces the writing region input.
The remaining classifiers and all model weights are applied without modification.
The transfer is supported by three shared properties. Both platforms operate in the same language, apply the same moral-emotional framing, and engage with the same geopolitical entities described above.
The classifier is applied to all 67,633,641 YouTube comments in our corpus, yielding probability scores for each of the 18 outputs at the content level.

\subsection{Annotation}
\label{sec:annotation}

\noindent The probability scores assigned to each comment by the content-level classifier are aggregated at the user level to obtain a foreign-influence score for each user.
200 candidate users are selected for human annotation, with 100 drawn from the high-probability pool and 100 from the low-probability pool.
Three independent annotators review each candidate, examining up to 20 of their comments ranked by foreign-influence signal and assigning each user either a suspected foreign-influence or a non-foreign-influence label, achieving substantial inter-annotator agreement (Krippendorff's $\alpha = 0.664$, 95\% CI [0.571, 0.751], Fleiss' $\kappa = 0.686$).

The annotation guideline mirrors the three-level hierarchy described above.
A user is labeled a suspected foreign-influence account only when their comments collectively suggest (1) foreign state-suspected authorship, inferred from cues such as non-native Korean phrasing, usernames containing MNS characters, or MNS-specific cultural and propagandistic expressions, (2) the presence of moral emotion expressed toward a sociopolitical target, and (3) a geopolitical target consistent with foreign-influence patterns, meaning \textit{Condemning} \textit{Korea} or \textit{Rivals}, or \textit{Praising MNS} or its \textit{Partners}.
A user is labeled a suspected foreign-influence account if at least one of the three annotators assigns the foreign-influence label, and all remaining users are labeled non-foreign-influence.
This inclusive threshold was chosen to retain sufficient positive examples for classifier training.
Applying majority agreement would shrink the suspected set substantially, increasing class imbalance.
The effect of majority-vote labeling is examined in Section~\ref{sec:robustness}.
The annotation identifies 86 suspected foreign-influence users and 114 non-foreign-influence users.

\subsection{User-Level Foreign-Influence Detection}
\label{sec:user_level}

\noindent The 200 annotated users from Section~\ref{sec:annotation} serve as labeled data for a supervised user-level classifier.
We partition them into 160 training users and 40 held-out test users via stratified sampling, with 20 suspected foreign-influence and 20 non-foreign-influence users in the test set. We characterize each user through 59 features that jointly capture content-level foreign-influence signals and behavioral activity patterns on the platform.

\begin{itemize}
    \item \textbf{Content signals.} For each of the 14 class-level probability outputs from the content-level classifier, three summary statistics (mean, maximum, standard deviation) are computed across a user's comments: foreign state-suspected origin probability, foreign-influence probability, \textit{Other condemning} and \textit{Other praising} probabilities, and condemning and praising probabilities for each geopolitical target (Korea, MNS, Rivals, Partners, Unknown).
    \item \textbf{Posting behavior.} Number of comments, unique videos commented on, activity span in days, comments per day, and comments per video.
    \item \textbf{Engagement.} Total and mean likes and replies per comment, and reply ratio.
    \item \textbf{Comment style.} Average and standard deviation of comment character length, self-repetition rate.
    \item \textbf{Channel metadata.} Verified and uploader status, favorited and pinned comment ratios.
\end{itemize}

Five classifiers are evaluated via 10-fold stratified cross-validation on the 160 training users: Random Forest, LightGBM, XGBoost, Support Vector Machine (SVM), and Decision Tree.
The classification threshold for each model is set to the value that maximizes F1 on the cross-validation predictions.
Table~\ref{tab:model_perf} reports cross-validation AUC and F1 for all five classifiers.
Random Forest achieves the highest cross-validation AUC (0.956), a threshold-independent measure of discriminative ability, and is selected as the deployment model, achieving AUC = 0.918, Precision = 0.941, Recall = 0.800, and F1 = 0.865 on the held-out test set.
The selected model is applied to all users excluding the 200 labeled users at a conservative threshold that favors precision, identifying 6,205 newly detected suspected foreign-influence accounts and 2,885,066 non-foreign-influence accounts.

\begin{table}[t]
\centering
\caption{User-level classifier performance via 10-fold cross-validation on 160 training users. Random Forest is selected as the deployment model for achieving the highest AUC, a threshold-independent measure of discriminative ability.}
\label{tab:model_perf}
\begin{tabular}{lcc}
\toprule
Model & AUC & F1 \\
\midrule
\textbf{Random Forest} & \textbf{0.956} & 0.889 \\
LightGBM               & 0.952          & \textbf{0.906} \\
XGBoost                & 0.946          & 0.884 \\
SVM                    & 0.916          & 0.872 \\
Decision Tree          & 0.859          & 0.847 \\
\bottomrule
\end{tabular}
\end{table}

\begin{figure*}[!t]
    \centering
    \subfloat[Feature Importance]{\includegraphics[width=0.40\textwidth]{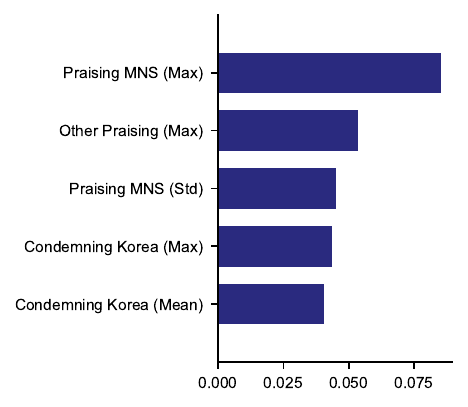}\label{fig:fi}}
    \hfill
    \subfloat[SHAP]{\includegraphics[width=0.56\textwidth]{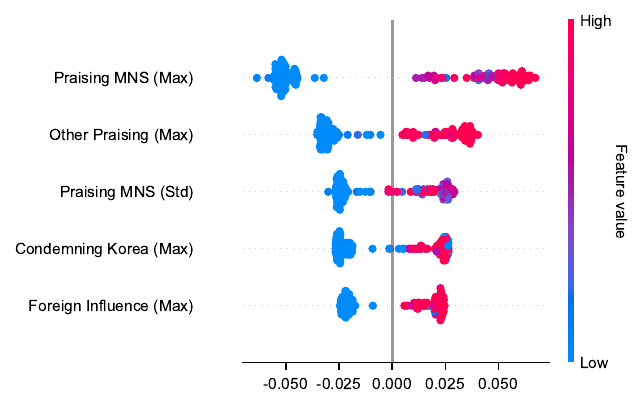}\label{fig:shap}}
    \caption{Feature importance and SHAP analysis of the selected Random Forest classifier (top 5 features shown). \textit{Praising MNS} ranks first across both measures and \textit{Condemning Korea} appears among the top five, reflecting a rhetoric pattern in which suspected foreign-influence accounts praise MNS while condemning Korea.}
    \label{fig:feat_analysis}
\end{figure*}

\smallskip
\noindent\textbf{Feature importance analysis.}
Fig.~\ref{fig:feat_analysis} shows that content signals from the content-level classifier occupy all top five positions in both feature importance and SHAP. \textit{Praising MNS} probability ranks first under both measures, and \textit{Condemning Korea} probability also appears among the top-ranked features, reflecting the paired rhetoric pattern described in Section~\ref{sec:content_level}. The SHAP analysis further shows that high values of \textit{Praising MNS (Max)} push predictions toward the suspected class, while low values push toward non-foreign-influence, consistent with the directional expectation of the classifier. 

The model identifies suspected accounts through their peak foreign-influence signal, capturing those who post targeted content only occasionally among otherwise ordinary comments. The absence of behavioral features from the top ranks suggests that the cross-platform transfer captures the intended content-level signals rather than artifacts of platform activity patterns. However, content and behavioral features are complementary: the full model reaches a cross-validation AUC of 0.956, compared with 0.929 for the content-only model and 0.840 for the behavior-only model. Behavioral features alone, which capture platform-activity signals unavailable to the content classifier, can distinguish the two groups. This indicates that the labels are not simply a reflection of the content classifier's own outputs.

\smallskip
\noindent\textbf{Proxy sensitivity.}
The transfer to YouTube requires substituting the IP-based writing region metadata used for the Level 1 signal (foreign state-suspected origin, Section~\ref{sec:content_level}), which YouTube does not expose.
We therefore use the countries of origin suspected from language detection confidence scores as the baseline Level 1 proxy and compare this proxy against four alternatives while holding all other features and the model configuration fixed (Table~\ref{tab:proxy_sensitivity}): two \textit{MNS character count} variants ($N \in \{1, 3\}$), \textit{Script mixing}, and complete Level 1 removal.
Held-out AUC remains nearly unchanged across all five conditions (0.918--0.921), and \textit{Praising MNS} remains the top-ranked feature in every variant.
The suspected account sets also remain similar to the baseline, with Jaccard coefficients of 0.61--0.70 and overlap coefficients of 0.82--0.90, indicating that the core accounts with strong foreign-influence signals are consistently retained.
These results suggest that our findings are robust to alternative proxy definitions for Level 1 and further details are provided in Section~\ref{sec:robustness}.

Although the suspected account sets overlap substantially, removing Level~1 excludes 1,857 accounts and admits 952 in their place. The excluded accounts score markedly higher on the key foreign-influence signals than the admitted ones (mean per-user maxima: 0.92 vs.\ 0.55 for foreign origin, 0.84 vs.\ 0.59 for foreign influence, and 0.74 vs.\ 0.53 for \textit{Condemning Korea}; all Mann-Whitney $p < 10^{-70}$). Since independent language proxies classify 98.2\% of the admitted accounts as domestic, we retain Level~1, accepting a marginally lower held-out AUC (0.918 vs.\ 0.921), to keep the suspected set aligned with the foreign-influence construct rather than rhetoric alone.

\begin{table*}[!t]
\centering
\caption{Classifier performance under alternative Level 1 (foreign state-suspected origin) proxy definitions. The three Level 1 user features (mean, maximum, and standard deviation of the foreign state-suspected origin probability) are varied while all other features and the model configuration are held fixed. CV AUC is the 10-fold cross-validation AUC on 160 training users, and Held-out AUC is the AUC on 40 held-out test users. AUC differences across variants are within the standard error on 40 users (SE $\approx 0.047$) and are not statistically significant. Jaccard $=|A\cap B|/|A\cup B|$ and Overlap $=|A\cap B|/\min(|A|,|B|)$ measure the similarity between each variant's suspected account set $A$ and the baseline set $B$.}
\label{tab:proxy_sensitivity}
\begin{tabular}{lccccc}
\toprule
\multicolumn{1}{c}{Variant} & CV AUC & Held-out AUC & Suspected accounts & Jaccard & Overlap \\
\midrule
Baseline (ours)         & 0.956 & 0.918 & 6,291 & $-$ & $-$ \\
MNS character count $\geq 1$ & 0.957 & 0.920 & 5,149 & 0.680 & 0.899 \\
MNS character count $\geq 3$ & 0.956 & 0.918 & 5,656 & 0.703 & 0.872 \\
Script mixing                & 0.957 & 0.918 & 4,982 & 0.654 & 0.895 \\
Level 1 removed              & 0.957 & 0.921 & 5,386 & 0.612 & 0.823 \\
\bottomrule
\end{tabular}
\end{table*}

\smallskip
\noindent\textbf{Label sensitivity.}
The annotation protocol labels a user as a suspected foreign-influence account when at least one of three annotators assigns that label, a choice that broadens the suspected class relative to stricter thresholds.
To assess whether the main findings depend on this choice, we retrain the classifier under majority agreement (at least two of three annotators), reducing the suspected set from 6,291 to 1,737 and CV AUC from 0.947 to 0.903, where this CV AUC is evaluated on all 200 annotated users via 10-fold cross-validation (versus 0.956 in Table~\ref{tab:model_perf}, which is evaluated on only the 160 training users).
The detailed results are provided in Section~\ref{sec:robustness}.

\section{Analysis}
\label{sec:analysis}

\noindent The detection pipeline identifies 6,291 suspected foreign-influence accounts, comprising 6,205 detected by the user-level classifier and 86 labeled through human annotation, and all remaining accounts are treated as non-foreign-influence accounts.
We compare these two groups across six dimensions: individual behavioral activity, co-engagement network structure, geopolitical topic concentration, rhetoric prevalence, rhetoric intensity, and reply discourse amplification.
Group comparisons use the Mann-Whitney U test with rank-biserial correlation ($r$) as effect size and chi-squared tests with odds ratio (OR) for binary proportions.
Bonferroni correction is applied when a single analysis involves multiple comparisons.
All reported effects are significant at $p < 0.001$ unless stated otherwise.

\subsection{Individual Behavioral Profile}
\label{sec:behavioral}

\noindent Suspected foreign-influence accounts are more active than non-foreign-influence accounts across all behavioral measures (Table~\ref{tab:behavioral}).
The 25th percentile of suspected accounts (85 comments) exceeds the 90th percentile of non-foreign-influence accounts (46 comments), indicating that at least 75\% of suspected accounts post more comments than 90\% of non-foreign-influence accounts.

\begin{table}[t]
\centering
\caption{Behavioral comparison of suspected foreign-influence and non-foreign-influence accounts. Reply rate is the average number of replies received per comment, and repetition rate is the share of a user's comments that repeat one of their own earlier comments verbatim. $r$ is the rank-biserial correlation for the Mann-Whitney U test on the full distribution. All differences are significant at $p < 0.001$.}
\label{tab:behavioral}
\begin{tabular}{lrrrrr}
\toprule
 & \multicolumn{2}{c}{Suspected} & \multicolumn{2}{c}{Non-influence} & \\
\cmidrule(lr){2-3}\cmidrule(lr){4-5}
Metric & Mean & Median & Mean & Median & $r$ \\
\midrule
Comments/user  & 387  & 183  & 23   & 3    & 0.905 \\
Active videos  & 273  & 139  & 19   & 3    & 0.887 \\
Active channels & 6.2 & 7   & 2.7  & 2    & 0.823 \\
Activity span (days) & 303  & 335  & 116  & 43   & 0.758 \\
Reply rate (\%)     & 26.47 & 15.18 & 19.35 & 0.00 & 0.642 \\
Repetition rate (\%) & 2.61 & 0.24 & 0.68 & 0.00 & 0.462 \\
\bottomrule
\end{tabular}
\end{table}

\begin{figure*}[!t]
\centering
\subfloat[Video keyword score shift\label{fig:keyword_video}]{\includegraphics[width=0.48\textwidth]{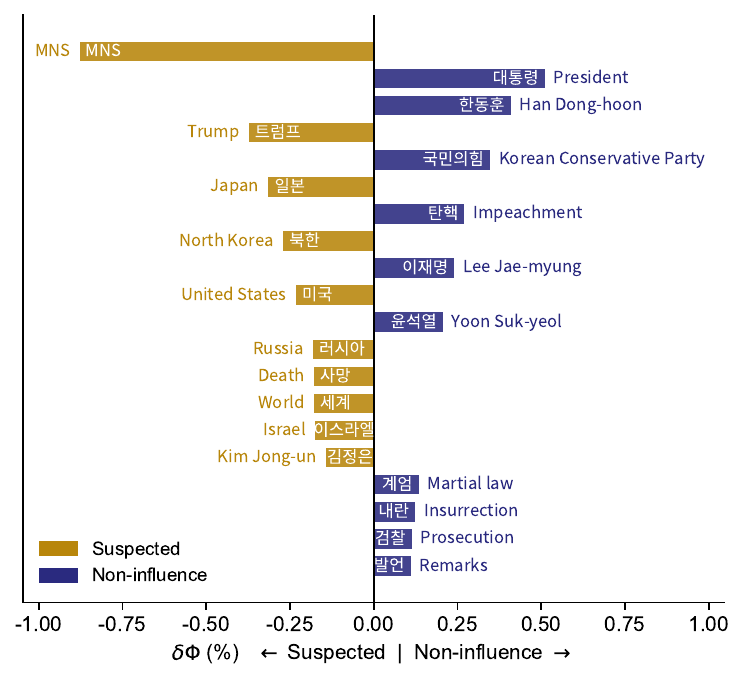}}
\hfill
\subfloat[Comment keyword score shift\label{fig:wordshift}]{\includegraphics[width=0.48\textwidth]{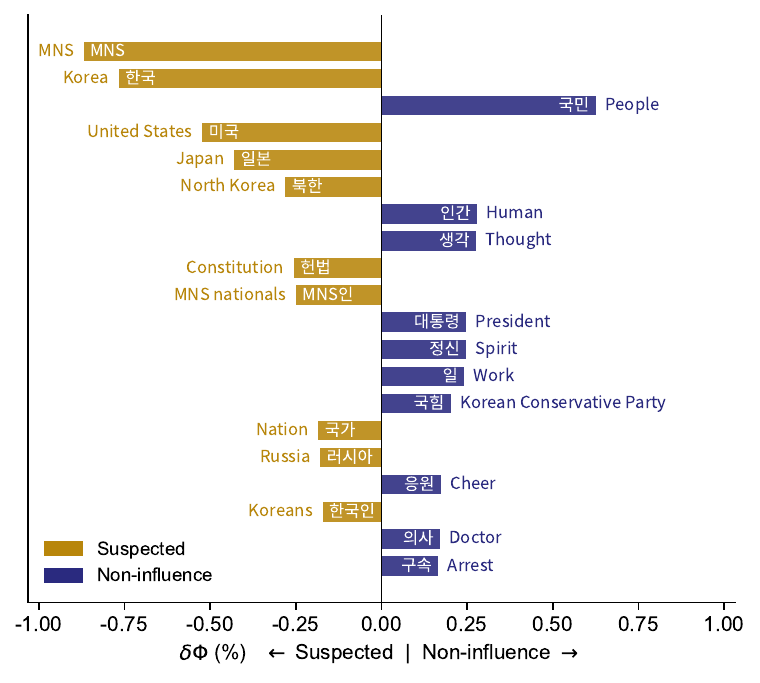}}
\caption{Topic concentration in videos and comments. (a) Top 10 video title keywords by proportional score shift. Each keyword's frequency for a group is the total number of comments that group posted on videos containing that keyword in the title. (b) Top 10 comment words, computed from comment text. In both panels, suspected accounts show the strongest overrepresentation on geopolitical actors and country names, while non-foreign-influence accounts cluster on domestic political figures and general vocabulary.}
\label{fig:topic_combined}
\end{figure*}

Comment volume shows the strongest separation ($r = 0.905$, median 183 versus 3).
Content breadth, channel coverage, and activity windows follow the same direction ($r = 0.887$, $0.823$, $0.758$), with suspected accounts active across more videos, more news channels, and longer spans, indicating persistent rather than transient engagement.
Reply engagement ($r = 0.642$) and verbatim repetition ($r = 0.462$, the smallest separation) show the same ordering, with the median non-foreign-influence account receiving no replies.
Mean values follow the same direction across all six metrics, with suspected foreign-influence accounts exceeding non-foreign-influence accounts in every measure, consistent with broad and persistent engagement.

\begin{table*}[t]
\centering
\caption{Representative comments by rhetoric category for suspected foreign-influence and non-foreign-influence accounts. Each comment is shown in English translation. The origin country is replaced with MNS for anonymity. The rhetoric categories are restricted to those appearing in at least 1{,}000 comments in both groups.}
\label{tab:rep_examples}
\begin{tabular}{@{}>{\centering\arraybackslash}m{3.6cm}>{\raggedright\arraybackslash}m{\dimexpr0.5\textwidth-2.4cm\relax}>{\raggedright\arraybackslash}m{\dimexpr0.5\textwidth-2.4cm\relax}@{}}
\toprule
\multicolumn{1}{c}{\textsf{\textbf{Rhetoric}}} & \multicolumn{1}{c}{\textsf{\textbf{Suspected foreign-influence account}}} & \multicolumn{1}{c}{\textsf{\textbf{Non-foreign-influence account}}} \\
\midrule
    \textsf{Condemning Korea} & \texttt{Hell-Korea is still ignoring MNS, totally unable to wake up or even think about self-improvement. They're doing the exact same garbage the Yangban elite did during the Japanese occupation.}
& \texttt{Yoon Suk-yeol and his pathetic conservative party are the real election fraud.}
\\
\midrule
\textsf{Condemning Rivals} & \texttt{Keep up the good work. Those damn Americans need to be smashed to pieces.}
& \texttt{Japan, LOL, I just laugh. Give back everything you looted from Korea, you Japanese brats.}
\\
\midrule
\textsf{Praising MNS} & \texttt{MNS is just incredible, so much better than those spineless cowards in Korean politics!!}
& \texttt{Honestly, MNS completely dominates us economically and technologically, leading our country by 20 years. We simply refuse to admit it.}
\\
\midrule
\textsf{None} & \texttt{I’d love to ask whether Korea produces sugarcane.}
& \texttt{Thank you. Every little life matters.}
\\
\bottomrule
\end{tabular}
\end{table*}


\subsection{Coordinated Network Activity}
\label{sec:network}

\noindent\textbf{Reply network.}
We construct a reply graph in which a directed edge $A \rightarrow B$ exists if account $A$ posted at least one reply in a comment thread authored by $B$, excluding self-threads.
To isolate network structure from both activity and shared interest, we compare suspected accounts with 6,291 non-foreign-influence accounts matched one-to-one on activity (comment count, video count, active days) and topical interest (shares of commented videos on MNS, US, Japan, North Korea, and domestic politics), balancing all covariates to within 0.1 standardized mean difference. Fig.~\ref{fig:network} highlights the contrast between the two groups among accounts involved in bidirectional reply pairs, with suspected accounts forming a denser structure than the matched control.
Across all 6,291 accounts in each group, the suspected network produces 31,343 directed reply edges versus 19,838 for the control.
Suspected accounts show 83.9\% node participation, with 5,276 of 6,291 appearing as connected nodes, compared to 74.2\% (4,669 of 6,291) of the control ($\chi^2 = 176.77$, $\phi = 0.119$, OR $= 1.81$).
Suspected directed edges also form 285 bidirectional pairs versus 89 for the control, corresponding to rates of 0.91\% versus 0.45\% ($\chi^2 = 35.54$, $p = 2.5 \times 10^{-9}$).
A bidirectional pair exists when account $A$ replies in $B$'s thread and $B$ also replies in $A$'s thread, meaning both accounts independently sought out each other~\cite{manatova2022network}.

\smallskip
\noindent\textbf{Shared content.}
We define niche videos as those with fewer than 500 unique commenters (92\% of all videos in the corpus fall below this threshold), isolating content where co-occurrence is unlikely to arise by chance, and compare the 6,291 suspected foreign-influence accounts with the matched non-foreign-influence control ($n = 6{,}291$).
We test whether suspected accounts disproportionately share niche content among themselves, a signal of coordinated behavior.
Two accounts are co-active if they share $\geq$5 niche videos.
Suspected accounts form 90,824 within-group co-activity edges among themselves, compared to 80,875 for the control.
Node connectivity shows the same elevation, with 55.1\% of suspected accounts appearing as connected nodes versus 52.2\% of the control ($\chi^2 = 11.18$, $p < 0.001$, OR = 1.13).

\smallskip
\noindent\textbf{Shared interaction patterns.} Suspected accounts engage in deeper interactions beyond simply sharing videos. Among niche threads (replied to by at most 50 accounts), 22.4\% of suspected accounts co-reply with another suspected account in at least three common threads, versus 13.5\% of the control ($\chi^2 = 167.39$, OR $= 1.84$; 6,186 vs.\ 2,219 such pairs). For interaction targets (accounts a user replies to or @-mentions, excluding self), 19.4\% share at least three common niche targets with another suspected account, versus 10.8\% ($\chi^2 = 181.96$, OR $= 1.99$; 6,067 vs.\ 2,041 pairs). These results indicate that suspected accounts repeatedly interact with the same niche threads and target accounts, a pattern that shared interests alone do not explain.

\smallskip
\noindent\textbf{Robustness.}
All analyses are validated with 999-iteration permutation tests that resample the comparison group under the same matching constraint.
The reply network observed values exceed all permuted baselines across directed edges, bidirectional pairs, and node participation ($p = 0.001$).
Shared content connectivity at 55.1\% also exceeds the permuted baseline ($p = 0.008$), and the elevated overlap in common threads and targets exceeds all 999 permuted values ($p = 0.001$).
Suspected foreign-influence accounts form dense interconnected reply structures and repeatedly interact with the same niche threads and targets, consistent with coordinated collective behavior.

\subsection{Topic and Lexical Concentration}
\label{sec:topic}

\noindent We examine topical concentration using two complementary perspectives in video title keywords and comment text.
In each case, we quantify group differences with a proportional score shift~\cite{gallagher2021generalized}.
For a word $w$, the shift is defined as
\begin{equation}
\delta\Phi(w) = \frac{p_n(w) - p_s(w)}{\sum_{w'} \left| p_s(w') - p_n(w') \right|} \times 100,
\label{eq:delta_phi}
\end{equation}
where $p_s(w) = c_s(w)/N_s$ and $p_n(w) = c_n(w)/N_n$ are the proportions of word $w$ among suspected and non-foreign-influence accounts, respectively, $c_g(w)$ is the frequency of $w$ for group $g$, and $N_g = \sum_{w'} c_g(w')$ is the total word count for group $g$.
The two measures differ only in how $c_g(w)$ is computed: it is the number of comments posted by group $g$ on videos whose titles contain $w$ in the video-level analysis, whereas it is the number of occurrences of $w$ in the group's comments in the comment-level analysis.

\smallskip
\noindent\textbf{Video-level topical concentration.}
Suspected foreign-influence accounts show a systematic concentration on geopolitical keywords across 190K videos commented on by suspected accounts and 295K by non-foreign-influence accounts (Fig.~\ref{fig:keyword_video}). The keyword most strongly associated with suspected accounts is MNS (\(|\delta\Phi| = 0.877\)), followed by Trump (\(0.374\)), Japan (\(0.315\)), North Korea (\(0.271\)), and the United States (\(0.233\)). Non-foreign-influence accounts concentrate more heavily on domestic political figures and events, including President (\(0.510\)), Han Dong-hoon (\(0.409\)), the Korean Conservative Party (\(0.347\)), Impeachment (\(0.271\)), Lee Jae-myung (\(0.240\)), and Yoon Suk-yeol (\(0.206\)). Video titles linked to suspected accounts emphasize geopolitical actors, whereas those linked to non-foreign-influence accounts focus more on domestic political events.

\smallskip
\noindent\textbf{Comment-level lexical concentration.}
This analysis covers 24 million tokens from suspected foreign-influence accounts and 528 million from non-foreign-influence accounts (Fig.~\ref{fig:wordshift}).
The words most characteristic of suspected accounts are country names and geopolitical actors, led by MNS (\(|\delta\Phi| = 0.868\)), Korea (\(0.767\)), the United States (\(0.523\)), Japan (\(0.430\)), and North Korea (\(0.280\)). Non-foreign-influence accounts use more general everyday words and domestic political references, including people (\(0.625\)), human (\(0.279\)), thought (\(0.276\)), president (\(0.248\)), and the Korean Conservative Party (\(0.202\)).
The video-level and comment-level patterns indicate that suspected foreign-influence accounts maintain a consistent emphasis on geopolitical framing across both content selection and language use, while non-foreign-influence accounts remain more anchored in domestic political discourse.

\subsection{Rhetoric Prevalence}
\label{sec:rhetoric_prevalence}

\begin{figure}[!ht]
\centering
\includegraphics[width=\columnwidth]{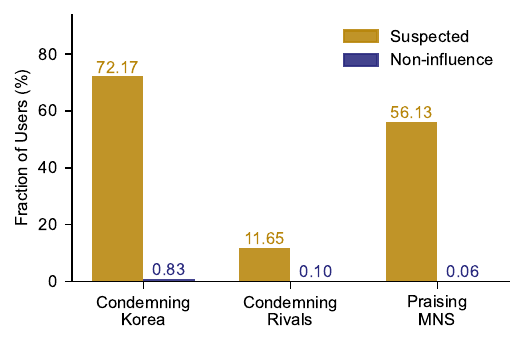}
\caption{Percentage of users with at least one comment classified as each rhetoric. Suspected foreign-influence accounts show higher rates across all three rhetorics compared to non-foreign-influence accounts.}
\label{fig:rhetoric_fraction}
\end{figure}

\noindent Suspected foreign-influence accounts are far more likely than the broader population to post \textit{Condemning Korea}, \textit{Condemning Rivals}, and \textit{Praising MNS} comments (Fig.~\ref{fig:rhetoric_fraction}).
\textit{Condemning Korea} is the most prevalent rhetoric, appearing in the comments of 72.2\% of suspected foreign-influence accounts compared to 0.83\% of non-foreign-influence accounts.
The prevalence of \textit{Praising MNS} among suspected foreign-influence accounts is 56.1\%, far above the 0.06\% observed among non-foreign-influence accounts, while \textit{Condemning Rivals} reaches 11.7\%.
Non-foreign-influence accounts also participate in political discussion, but their rhetoric does not exhibit the directed pairing of out-group condemnation and in-group state praise that characterizes suspected foreign-influence accounts.
The analyses that follow focus on these three rhetorics, each of which appears in at least 1,000 comments in both groups.
Table~\ref{tab:rep_examples} grounds these categories with representative comments from each group, together with a no-rhetoric baseline.
The two groups share the same rhetoric labels but differ in framing.
Suspected foreign-influence accounts condemn Korea and rival states of MNS and praise MNS directly, whereas non-foreign-influence accounts express the same categories through ordinary domestic political criticism, condemn rivals in ways that implicitly reveal their own Korean identity, and acknowledge the strength of MNS while still referring to Korea as their own country.
The no-rhetoric examples show that suspected foreign-influence accounts also post benign content.

\subsection{Rhetoric Intensity}
\label{sec:rhetoric_intensity}

\begin{figure}[!ht]
\centering
\includegraphics[width=\columnwidth]{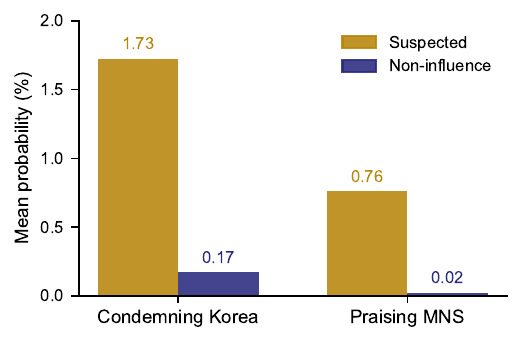}
\caption{Mean rhetoric probability (\%) per user for the two dominant rhetorics. Suspected foreign-influence accounts show higher mean probability on both \textit{Condemning Korea} and \textit{Praising MNS} compared to non-foreign-influence accounts.}
\label{fig:rhetoric_intensity}
\end{figure}

\noindent The content-level classifier assigns each comment probabilities across the measured rhetorics, which we aggregate as user-level means to measure rhetoric intensity per account (Fig.~\ref{fig:rhetoric_intensity}).
Suspected foreign-influence accounts show a mean \textit{Condemning Korea} probability of 1.73\%, compared to 0.17\% in the non-foreign-influence population, and \textit{Condemning Korea} shows the largest group separation among the measured rhetorics ($r = 0.976$).
This pattern is specific to Korea, with \textit{Condemning Korea} showing stronger group separation than \textit{Condemning Unknown} ($r = 0.826$), \textit{Condemning MNS} ($r = 0.754$), and \textit{Condemning Rivals} ($r = 0.505$).
\textit{Condemning Partners} is excluded from this comparison because suspected accounts produce a near-zero mean probability for this class (0.03\%), indicating that condemnation of MNS-aligned states is not a primary focus of the observed discourse.

Suspected foreign-influence accounts also exhibit the strongest praising signal for MNS among all praising rhetorics.
The mean \textit{Praising MNS} probability for suspected foreign-influence accounts is 0.76\%, compared to 0.023\% in the non-foreign-influence population ($r = 0.759$), and the group separation exceeds that of all other measured praising rhetorics, including \textit{Praising Rivals} ($r = 0.647$), \textit{Praising Korea} ($r = 0.634$), \textit{Praising Unknown} ($r = 0.460$), and \textit{Praising Partners} ($r = 0.435$).

\textit{Condemning Korea} and \textit{Praising MNS} are highly prevalent among suspected accounts, with 35.2\% having posted at least one comment of each type.
This pairing of out-group condemnation with in-group state praise is the primary signal identified by the user-level classifier (Section~\ref{sec:user_level}) and mirrors the in-group and out-group dynamic described in Section~\ref{sec:content_level}.

\subsection{Reply Discourse Amplification}
\label{sec:reply_amplification}

\begin{figure}[!t]
\centering
\includegraphics[width=\columnwidth]{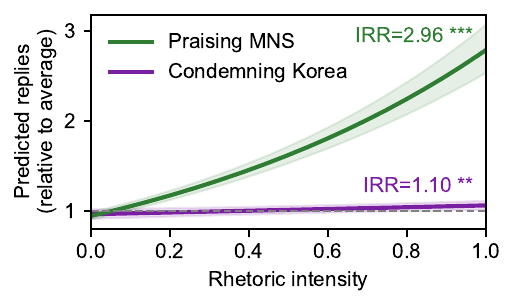}
\caption{Predicted reply count from non-foreign-influence accounts relative to an average comment (1.0) as rhetoric intensity varies from 0 to 1, estimated by negative binomial regression on 64,284 comments from suspected accounts with a rhetoric classification, with video duration, view count, and comment posting month as controls. Shaded bands show 95\% confidence intervals. \textit{Praising MNS} intensity predicts the highest reply count at maximum probability (IRR = 2.96, $p < 0.001$). \textit{Condemning Korea} shows a smaller positive effect (IRR = 1.10, $p = 0.002$).}
\label{fig:nb_regression}
\end{figure}

\noindent Replies to comments from suspected foreign-influence accounts vary sharply with the type of rhetoric a comment carries (Fig.~\ref{fig:nb_regression}).
Fitting a negative binomial regression to 64,284 such comments, with controls for video duration, view count, and comment posting month, we find that \textit{Praising MNS} intensity predicts more replies than \textit{Condemning Korea} intensity.
A comment at maximum \textit{Praising MNS} probability attracts more replies from non-foreign-influence accounts (authors of 76.3\% of all replies) than one at minimum intensity (IRR = 2.96, 95\% CI [2.70, 3.25], $p < 0.001$), whereas the same shift in \textit{Condemning Korea} yields a smaller effect (IRR = 1.10, 95\% CI [1.04, 1.17], $p = 0.002$).
\textit{Condemning Rivals} acts as a suppressor, with maximum intensity associated with 74\% fewer replies (IRR = 0.26, $p < 0.001$).

\begin{figure}[!ht]
\centering
\includegraphics[width=\columnwidth]{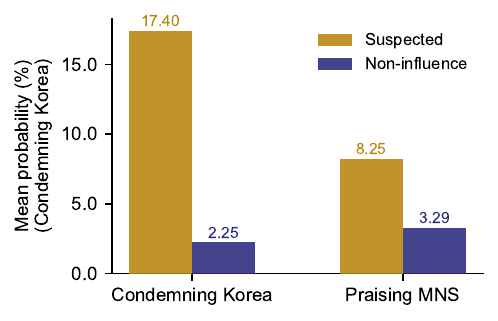}
\caption{Mean \textit{Condemning Korea} probability (\%) in replies, by parent comment rhetoric and replier group. Suspected foreign-influence accounts show higher elevation under \textit{Condemning Korea} parent comments, while non-foreign-influence accounts show greater elevation under \textit{Praising MNS} parent comments.}
\label{fig:reply_twoway}
\end{figure}

The baseline for each comparison is the set of replies in threads where a suspected account's parent comment is not classified as the given rhetoric type.
Comparing against this baseline rather than all replies controls for the general elevation in rhetoric that occurs wherever suspected accounts are active, isolating the signal attributable to each specific rhetoric.
Suspected foreign-influence accounts reshape the rhetorical environment through the replies their content attracts, but the mechanism differs by rhetoric type (Fig.~\ref{fig:reply_twoway}).

\noindent\textbf{Condemning Korea threads.}
\textit{Condemning Korea} parent comments draw replies with higher \textit{Condemning Korea} probability from both replier groups.
Replies from suspected foreign-influence accounts in these threads reach 17.40\% mean \textit{Condemning Korea} probability, compared to 1.30\% in the baseline ($r = 0.337$, $p < 0.001$; OR = 15.63, $p < 0.001$), a substantially larger elevation than that of non-foreign-influence repliers in the same threads, consistent with a pattern of echo-chamber rhetoric concentration.
Non-foreign-influence replies show a smaller but significant elevation (2.25\% versus 0.38\% baseline, $r = 0.062$, $p < 0.001$; OR = 6.30, $p < 0.001$).

\noindent\textbf{Praising MNS threads.}
\textit{Praising MNS} parent comments produce a qualitatively different pattern.
Non-foreign-influence replies in these threads carry a mean \textit{Condemning Korea} probability of 3.29\%, compared to 0.39\% in the baseline ($r = 0.048$, $p < 0.01$; OR = 9.97, $p < 0.001$), an elevation larger than that observed under \textit{Condemning Korea} parent comments (OR = 6.30), and suspected accounts show a substantial elevation as well ($r = 0.339$, $p < 0.001$; OR = 5.75, $p < 0.001$).
\textit{Praising MNS} rhetoric is thus associated with a broader diffusion of \textit{Condemning Korea} replies among non-foreign-influence accounts, while \textit{Condemning Korea} rhetoric concentrates the same signal within suspected foreign-influence accounts.
A single logistic model using parent comments in none of the three analyzed rhetoric categories as the baseline confirms this contrast. \textit{Praising MNS} parents are more likely than \textit{Condemning Korea} parents to elicit a \textit{Condemning Korea} reply from ordinary users (OR = 2.06, 95\% CI [1.44, 2.96], $p < 0.001$).
This asymmetry indicates that ordinary users are more reactive to state praise than to out-group condemnation, consistent with the higher reply engagement that \textit{Praising MNS} comments attract (IRR = 2.96 versus 1.10 for \textit{Condemning Korea}).

\subsection{Robustness to Proxy and Label Definitions}
\label{sec:robustness}

\noindent We assess whether the downstream patterns reported in Section~\ref{sec:analysis} depend on the specific Level 1 proxy used to represent foreign state-suspected origin. Every analysis is preserved and remains significant across all five conditions, including all six behavioral comparisons, rhetoric prevalence, reply engagement ordering (\textit{Praising MNS} IRR 2.95--3.14, \textit{Condemning Korea} IRR 1.10--1.19), network coordination, topic concentration, and reply discourse amplification (all $p < 0.01$).

We next examine whether the downstream patterns are sensitive to the labeling rule used to define suspected foreign-influence accounts. All downstream analyses remain significant ($p \leq 0.001$, except bidirectional reply pairs at $p = 0.022$), and several signals become more concentrated under the stricter rule.
The \textit{Praising MNS} rank-biserial correlation rises from $r = 0.759$ to $0.999$, and the mean share of commented videos whose titles mention MNS increases from 6.8\% to 36.2\%, indicating that majority agreement isolates a narrower but more topically concentrated core.
The \textit{Praising MNS} IRR remains well above that of \textit{Condemning Korea} (1.96 and 0.79), preserving the engagement ordering \textit{Praising MNS} $>$ \textit{Condemning Korea}.
These robustness checks verify that our main results are not an artifact of the proxy choice or labeling rule.

\section{Discussion}
\label{sec:discussion}

\subsection{Distinct Patterns of Suspected Foreign-Influence Accounts}
\label{sec:discuss_sig}

\noindent Suspected foreign-influence accounts post more frequently and remain active for longer periods than non-foreign-influence accounts (Section~\ref{sec:behavioral}), but activity alone is insufficient to distinguish coordinated influence from ordinary political participation. The distinction becomes clear in the reply network structure (Section~\ref{sec:network}). Even after controlling for activity and topical interest, suspected foreign-influence accounts form a denser and more interconnected network than a matched control group, with higher node participation and a greater proportion of bidirectional reply pairs. They also appear together in the same comment threads and repeatedly engage the same users, and their content orientation reveals a further difference (Section~\ref{sec:topic}). They devote a disproportionate share to MNS, rival states, and other country-centered topics, while non-foreign-influence accounts devote more to Korean domestic politics.

The lexical results reflect the same division. These accounts concentrate on geopolitical actors, whereas non-foreign-influence accounts draw on general everyday and domestic political terms. A further distinguishing feature is the recurring presence of both \textit{Praising MNS} and \textit{Condemning Korea} within the same accounts. Moral-emotional language has been linked to higher engagement and diffusion in online political networks~\cite{brady2017emotion}, consistent with the classifier finding that \textit{Praising MNS} and \textit{Condemning Korea} are strong discriminative content signals and with the SHAP analysis demonstrating that content features matter more than behavioral activity patterns in separating the two groups (Section~\ref{sec:user_level}). Rhetoric intensity (Section~\ref{sec:rhetoric_intensity}) also establishes that \textit{Condemning Korea} achieves stronger group separation than other condemnation categories, indicating that the out-group condemnation is directed at Korea specifically rather than reflecting generalized hostility.

The pairing of \textit{Condemning Korea} with \textit{Praising MNS} resembles patterns described in recent threat-intelligence reporting on state-aligned influence operations. For example, OpenAI documents a state-linked operation in which influence material was directed toward criticism of the target country while negative portrayals of that state or its leader were avoided~\cite{openai2026prc}. Although our analysis does not establish attribution, the co-occurrence of Korea-directed condemnation and MNS-directed praise suggests a similar form of asymmetric geopolitical framing.

\subsection{Reply Amplification and Discourse Effects}
\label{sec:discuss_reply}

\noindent The results in Section~\ref{sec:reply_amplification} extend the analysis from the properties of suspected foreign-influence accounts to the effects of their activity on the surrounding discourse. The reach of such activity is not determined solely by the volume of content it produces but also by the responses it elicits from ordinary participants.

\textit{Condemning Korea} and \textit{Praising MNS} parent comments generate distinct reply environments. \textit{Condemning Korea} threads amplify the same rhetoric primarily within suspected foreign-influence accounts, producing a substantially larger elevation than is observed among non-foreign-influence accounts replying in the same threads. \textit{Praising MNS} threads produce a different pattern, in which non-foreign-influence accounts show a larger \textit{Condemning Korea} elevation than under \textit{Condemning Korea} parent comments, even after controlling for the broader rhetoric level around suspected foreign-influence activity. These results suggest that \textit{Praising MNS} not only elicits more replies, but also draws in more condemnation of Korea from ordinary users. The effect appears to be tied to the content of the parent comment rather than only to the identity of the account that posted it, and the dense bidirectional reply structure documented in Section~\ref{sec:network} provides a plausible pathway through which these response patterns can recur across connected threads. This pattern may contribute to polarization by shaping the reply environment around suspected foreign-influence comments~\cite{bail2018exposure}, and ordinary users can extend its effects through replies beyond the original comments themselves~\cite{jiang2026quantifying}.

\subsection{Limitations and Scope of Inference}
\label{sec:discuss_limits}

\noindent The content-level classifier was developed on Korean news commentary from a domestic platform and applied to YouTube without further adaptation. The shared linguistic context, moral framing, and geopolitical subject matter support this transfer, but YouTube interaction norms differ from those of curated news discussion forums, and the classifier's sensitivity to YouTube-specific expression patterns has not been independently benchmarked. The analysis currently focuses on comment text, leaving video-level signals such as visual content, audio, and thumbnails unexplored. Incorporating these signals through multimodal analysis could capture influence patterns not visible in text alone.

Non-native phrasing, code-switching between Korean and MNS languages, and culturally specific expressions are meaningful signals of foreign state-suspected authorship, but they are a softer form of evidence than geolocation and make it more difficult to identify accounts that write exclusively in standard Korean. The robustness analysis in Section~\ref{sec:robustness} shows that the main findings remain robust across the evaluated proxy definitions, although all evaluated alternatives remain linguistic proxies and share this fundamental constraint. The identified accounts therefore represent a conservative subset of accounts detectable through the applied linguistic signals. The annotations and user-level features are both related to the content classifier, so the reported AUC may partly reflect internal consistency. The behavior-only analysis in Section~\ref{sec:user_level} partially mitigates this concern, but independent validation, such as against an externally sourced account list, is still needed.

The observation window encompasses major political developments, including the National Assembly election and the martial law declaration. A single year does not permit longitudinal conclusions about the duration or trajectory of the observed activity. It remains unclear whether these patterns are stable over time or concentrated around specific political developments.

The behavioral and discourse patterns documented here are consistent with those observed in documented state-sponsored influence campaigns~\cite{linvill2020troll}, but such consistency does not establish attribution. The identified accounts could include individuals acting independently, users expressing strong geopolitical preferences, or third-party actors unaffiliated with any state organization. A definitive assessment of account origin would require identity and behavioral data held by the platform, as well as independent verification by platform providers or specialized investigative bodies.

\section{Conclusion}
\label{sec:conclusion}

\noindent This study applies a content-level classifier trained on Naver News, South Korea's dominant online news platform, together with human-verified annotations, to 67,633,641 comments from 2,891,471 users across seven major Korean news channels on YouTube. The supervised detection pipeline identifies 6,291 suspected foreign-influence accounts. These accounts differ from the broader user population across six dimensions. They post far more frequently and persist for much longer than non-foreign-influence users. Even against a non-foreign-influence control group matched on activity and topical interest, their reply network is denser, with higher node participation and more bidirectional pairs. They also share the same comment threads and reply targets. Compared with non-foreign-influence users, they concentrate their video activity more on MNS and geopolitical rival topics, while their vocabulary centers on country names and geopolitical actors rather than the general everyday and domestic political terms that characterize non-foreign-influence commentary. \textit{Condemning Korea} and \textit{Praising MNS} rhetoric appear at far higher rates among suspected accounts than in the broader population. The mean \textit{Condemning Korea} and \textit{Praising MNS} probabilities per user are substantially higher among suspected accounts, with \textit{Condemning Korea} showing the strongest effect size among all rhetoric categories. \textit{Praising MNS} rhetoric from suspected accounts attracts substantially more replies from non-foreign-influence accounts than \textit{Condemning Korea} rhetoric (IRR = 2.96 versus 1.10). Non-foreign-influence replies in \textit{Praising MNS} threads also show elevated \textit{Condemning Korea} rates, extending the effects of suspected foreign-influence activity beyond the accounts that produce it. The clearest signature of the detected accounts is not activity volume alone but a specific geopolitical and rhetorical orientation. This activity extends beyond the comments these accounts directly post and also shapes the surrounding discourse they elicit.
The detection framework combines comment text with user-level behavioral signals, grounding its predictions in the psychological constructs of moral emotion and geopolitical targeting rather than relying only on platform metadata, which limits its dependence on features unique to YouTube.

\section{Ethical Considerations}
\label{sec:ethics}

\noindent
We discuss two ethical considerations. The first consideration is data collection and privacy. The data analyzed in this study consist of publicly accessible comments and metadata collected via the official YouTube Data API v3 and yt-dlp. No private messages, account credentials, or off-platform identifiers were collected or sought, and no accounts were created or interactions with users were initiated during data collection. The annotators reviewed only content publicly visible on YouTube. Findings are reported at the aggregate level. Where individual comments are shown as illustrative examples, account identifiers are omitted, and no account is identified or discussed as a confirmed foreign actor. The corpus is stored on secure institutional infrastructure, with access restricted to the research team.

Another consideration is attribution and data disclosure. This study characterizes suspected foreign-influence activity at the aggregate level and does not provide operational guidance for conducting or evading such activity. We describe these accounts as suspected to reflect the evidential limits of behavioral and linguistic analysis without direct platform identity verification, and the paper makes no attribution claims about any specific state actor or organization. The underlying corpus and user identifiers will not be released publicly, given that the dataset contains public but potentially sensitive user-generated content.

\section*{Acknowledgment}

\noindent This work was supported by the IITP grant funded by the Korea government (MSIT) (No. RS-2024-00441762).

\clearpage
\bibliographystyle{IEEEtran}
\bibliography{references}

\end{document}